\documentclass[10pt, conference]{IEEEtran}
\IEEEoverridecommandlockouts

\usepackage[noadjust]{cite} 
\usepackage{amsmath,amssymb,amsfonts}
\usepackage{graphicx}
\usepackage{textcomp}
\usepackage{xcolor}
\usepackage[a4paper, top=19mm, bottom=29mm, left=13mm, right=13mm]{geometry}
\def\BibTeX{{\rm B\kern-.05em{\sc i\kern-.025em b}\kern-.08em
    T\kern-.1667em\lower.7ex\hbox{E}\kern-.125emX}}

\usepackage{pgfplots}
\pgfplotsset{compat=1.18}
\usepackage{mathtools}
\usepackage{algorithm}
\usepackage[noEnd=true]{algpseudocodex}

\usepackage{booktabs}
\usepackage{fancyvrb}
\usepackage{multirow}
\usepackage{diagbox}
\usepackage{tikz}
\usepackage{numprint}
\usepackage{url}
\usepackage{colortbl}
\usepackage{dhucs} 
\usepackage[font=small]{caption}
\usepackage{enumitem} 
\usepackage{makecell} 
\usepackage{mathtools}
\usepackage[noEnd=true]{algpseudocodex}
\usepackage{fancyvrb}
\usepackage{numprint}
\usepackage{url}

\usepackage{tabularx}
\usepackage{bm}

\newcommand\refFigure[1]{Fig.~\ref{#1}}
\newcommand\refTable[1]{Table~\ref{#1}}

\newcommand\korean[1]{}
\newcommand\blind[1]{XXXX}

\renewcommand{\baselinestretch}{0.97}

\begin{document}
\bstctlcite{BSTcontrol}

\title{EMLUT: A Programmable Nonlinear Function Accelerator for Edge AI}
\author{
    Inho Nam$^{\dag}$, Jaeseok Lee$^{\dag}$, Hyunseok Kwak, and Woojoo Lee$^{*}$ \\
    Department of Intelligent Semiconductor Engineering, Chung-Ang University, Seoul, Korea \\
    \{inho9104, jask0610, goaxhf11, space\}@cau.ac.kr
    \thanks{
This work was supported in part by Institute of Information \& Communications Technology Planning \& Evaluation (IITP) grants funded by the Korea government (MSIT) (No. RS-2023-00277060), and in part by the National Research Foundation of Korea (NRF) grant funded by MSIT (No. RS-2024-00345668)

        $^{\dag}$~Inho Nam and Jaeseok Lee contributed equally to this work. 
        
        $^{*}$~Woojoo Lee is the corresponding author.}
    }
\maketitle

\begin{abstract}
\boldmath
As linear computation in AI workloads becomes increasingly efficient,
nonlinear operations such as activation, normalization, and Softmax are
becoming a key bottleneck in resource-constrained edge systems.
Yet existing approaches face an efficiency--programmability trade-off.
We present EMLUT, a programmable accelerator that executes diverse nonlinear
functions on shared hardware resources.
EMLUT lowers simplified Exponential-Minus-Log (EML) graphs into
micro-operations using base-2 logarithmic number system (LNS) arithmetic.
LOG and EXP share a coefficient lookup table (LUT) and interpolator using search-free
reverse addressing and residual correction, while hardware-aware static
scheduling determines operation timing and data mapping at compile time.
In an FPGA prototype of an EMLUT-integrated processor, EMLUT
achieves $27.1$--$94.6\times$ speedup over software execution on the RISC-V
core across six nonlinear kernels.
With the INT8 GEMM configuration unchanged, nonlinear offloading to EMLUT
yields $6.80$--$8.54\times$ end-to-end speedup for DeiT-Tiny inference.
Under a common 14\,nm, 100\,MHz flow, EMLUT reduces energy per output by
$90.5$--$93.3\%$ relative to the lower-energy programmable peer
for each evaluated kernel.
On Qwen2.5-3B and GPT-2, EMLUT increases WikiText-2 perplexity by at most
$0.678\%$ over FP32.
\unboldmath
\end{abstract}


\section{Introduction}
\label{sec:introduction}

\begin{figure}[t]
\centering
\includegraphics[
    width=0.96\columnwidth,
    trim={0.5cm 0cm 0.5cm 0cm},
    clip
]{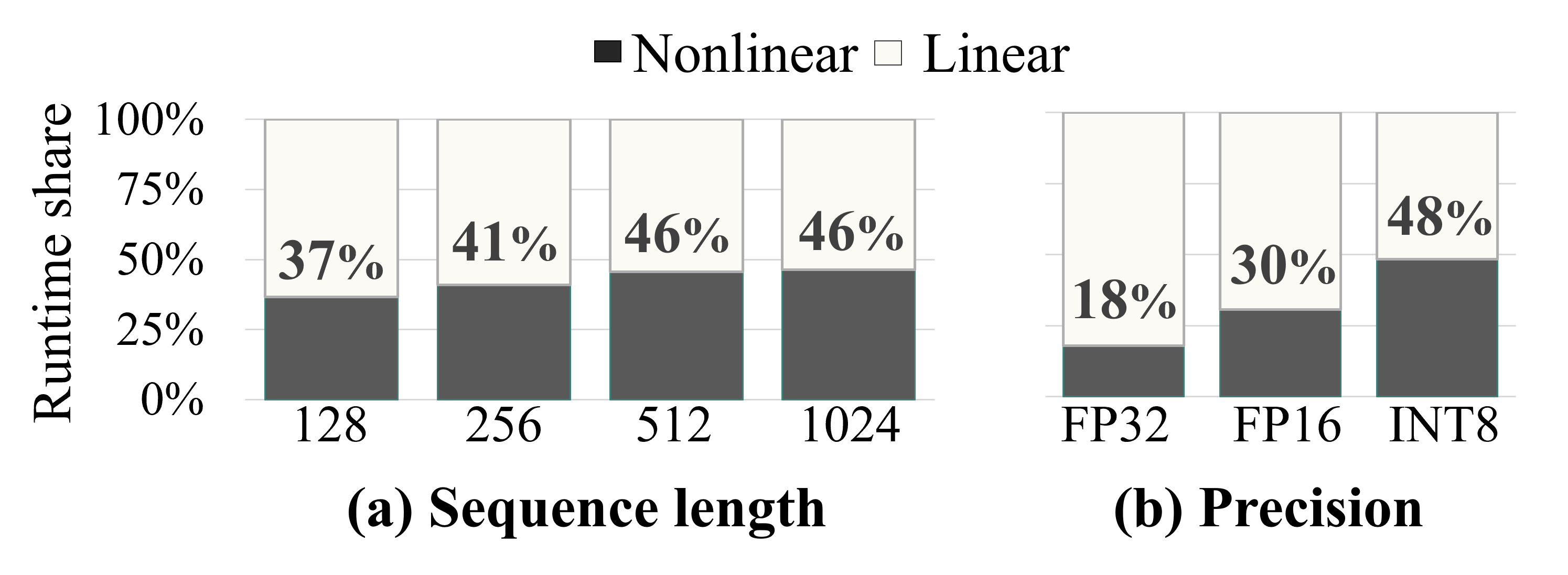}
\vskip -8pt
\caption{Increasing nonlinear runtime share with
(a) longer sequences~\cite{Qin:PICACHU25} and
(b) lower linear-operation precision~\cite{Zhao:QUARK25}.}
\label{fig:motivation}
\end{figure}

AI inference is expanding beyond data centers toward resource-constrained
edge devices, increasing demand for energy- and area-efficient hardware
acceleration~\cite{Liu:DAC26,Buccolini:DATE26}.
Quantization and specialized hardware have made linear kernels, particularly general matrix multiplication (GEMM) and general matrix-vector multiplication (GEMV), increasingly efficient~\cite{geng:DATE26}, shifting a larger share of execution time toward nonlinear operations~\cite{Wang:NonlinearTCAD25}.
As Fig.~\ref{fig:motivation} shows, longer sequences~\cite{Qin:PICACHU25}
and lower linear-operation precision~\cite{Zhao:QUARK25} further amplify
this shift, making nonlinear acceleration increasingly important for
end-to-end efficiency.


As neural architectures evolve, nonlinear operations are also diversifying:
normalization has expanded from batch normalization to layer normalization
and RMSNorm, alongside evolving activation and gating
functions~\cite{Zhang:RMSNorm19,Ramachandran:Swish18,Shazeer:SwiGLU20}.
Kolmogorov--Arnold networks (KANs) further explore learnable spline-based
univariate functions in place of fixed activations~\cite{Liu:KAN25}.
These trends call for flexible support for evolving nonlinear computations
beyond a small, predefined function set.

Existing solutions include function-specific approximation and programmable
architectures~\cite{Wu:SevenNF25,Chen:Huicore22}.
Approaches based on lookup tables (LUTs) and polynomials efficiently evaluate target functions
but rely on function-specific intervals, coefficients, or LUT
entries~\cite{Yu:NNLUT22,Reggiani:FlexSFU23,Du:UnifiedNF25,Prasad:PACELite25,Yoon:LUTAPP26,Yu:NLI26}.
Extending support therefore requires coefficient generation, storage, or
reconfiguration, while some methods additionally use offline optimization
or calibration to meet accuracy targets.
Programmable architectures such as coarse-grained reconfigurable
architectures (CGRAs) instead map computations onto configurable
resources~\cite{Alexandris:DATE26}.
Recent nonlinear accelerators use such resources to execute
function-dependent dataflows~\cite{Qin:PICACHU25,dai2026lora,prasad2026nxcgra}.
However, configurable datapaths, interconnects, and configuration storage
introduce hardware and control overhead, creating an
efficiency--programmability trade-off.

The recently proposed Exponential-Minus-Log (\textbf{EML}) formulation
constructively expresses basic arithmetic operations and a range of
elementary functions through repeated composition of a single binary
operator and the constant $1$~\cite{Odrzywolek:EML26}:
\begin{equation}
\operatorname{eml}(x,y)=\exp(x)-\ln(y).
\label{eq:eml}
\end{equation}
This common representation does not itself ensure efficient execution:
literal evaluation repeatedly invokes EXP, LOG, and subtraction, requiring
hardware-friendly translation that balances approximation accuracy,
hardware cost, and execution overhead.

This paper presents \textbf{EMLUT}, a programmable nonlinear accelerator
that executes diverse functions on shared hardware resources.
EMLUT simplifies EML-derived graphs and lowers them into micro-operations
($\mu$OPs) using base-2 logarithmic number system (LNS) arithmetic.
A shared LOG--EXP datapath reduces conversion hardware cost, while compile-time static scheduling reduces runtime-control overhead.
In an FPGA prototype of an EMLUT-integrated RISC-V processor, EMLUT
achieves $27.1$--$94.6\times$ speedup across six nonlinear kernels and
$6.80$--$8.54\times$ end-to-end (E2E) speedup for W8A8 DeiT-Tiny inference.
Under a common 14-nm, 100-MHz implementation flow, EMLUT reduces energy per
output by $90.5$--$93.3\%$ relative to prior programmable nonlinear
accelerators.
Evaluation on Qwen2.5-3B and GPT-2 yields at most a $0.678\%$ relative
WikiText-2 perplexity increase over FP32 baselines.

The main contributions are:
\begin{itemize}[leftmargin=*, nosep, topsep=0pt]
\item \textbf{EML-based lowering with base-2 LNS arithmetic:}
We map simplified EML-derived graphs to common $\mu$OP sequences, avoiding
costly arithmetic and unnecessary domain conversions.

\item \textbf{Shared LOG--EXP approximation datapath:}
LOG and EXP share a coefficient LUT and piecewise-linear (PWL)
interpolator using search-free reverse addressing, canonical signed-digit
(CSD) arithmetic, and residual correction.

\item \textbf{Hardware-aware static scheduling:}
We determine $\mu$OP timing and data mapping at compile time under
dependency and resource constraints for lightweight runtime replay.
\end{itemize}

\vspace{0.1em}
\section{Background and Design Motivation}
\label{sec:background}

The EML formulation represents diverse functions as computation graphs by
recursively composing the operator in Eq.~\eqref{eq:eml} with the constant
$1$, with outputs feeding subsequent operations.
EMLUT uses this representation for shared hardware execution and, before
mapping, eliminates redundant subexpressions and cancellable inverse-function
pairs such as consecutive EXP--LOG operations instead of directly evaluating
every EXP, LOG, and subtraction.
Because these symbolic transformations precede approximation, they do not
assume exact cancellation between separately approximated LOG and EXP outputs.

\begin{table}[!t]
\centering
\caption{Comparison of inverse-address search overhead for an
$N_s$-segment coefficient LUT.}
\vskip -2pt
\label{tab:inverse_search}
\renewcommand{\arraystretch}{1.25}

\resizebox{0.94\columnwidth}{!}{%
\footnotesize
\begin{tabular}{lcc}
\hline
& {~~~Search Comparators~~~} & {~~~~Search Steps~~~} \\
\hline
Binary search & $O(1)$ & $O(\log N_s)$ \\
Parallel search & $O(N_s)$ & $O(1)$ \\
\rowcolor{gray!15}
\textbf{EMLUT} & $\mathbf{0}$ & $\mathbf{0}$ \\
\hline
\end{tabular}%
}

\par\vspace{4pt}
\begin{minipage}{0.94\columnwidth}
\footnotesize
Search steps count only inverse-interval comparison rounds; address
generation, LUT access, and interpolation are excluded.
\end{minipage}
\vspace{0.6em}
\end{table}

To reduce arithmetic cost, EMLUT exploits base-2 LNS, which maps
multiplication, division, and square root to low-cost log-domain
arithmetic~\cite{Johnson:ELMA18,Zhao:LNSMadam22}.
A nonzero $x$ is represented by sign $s_x$ and log magnitude $\ell_x$ as
\begin{equation}
x=(-1)^{s_x}2^{\ell_x},
\qquad
\ell_x=\log_2|x|.
\label{eq:lns_repr}
\end{equation}
The corresponding operations on logarithmic magnitudes are
\begin{equation}
\ell_{xy}=\ell_x+\ell_y,\qquad
\ell_{x/y}=\ell_x-\ell_y,\qquad
\ell_{\sqrt{x}}=\frac{\ell_x}{2},
\label{eq:lns_arithmetic}
\end{equation}
where the square-root relation assumes $x>0$.
These operations replace multiplication, division, and square root
primarily with addition, subtraction, and shifts.

EMLUT uses these identities for \emph{lowering}, translating EML-derived
graphs into hardware-supported $\mu$OP sequences.
Constant scaling converts EML's natural-base EXP and LOG to base-2
operations within the same execution framework.
In EMLUT, general addition/subtraction and external inputs/outputs remain in
the linear domain, so LOG--EXP conversions are still required, making their
hardware cost important to realizing the benefits of LNS-based execution.

Prior designs exploit LOG--EXP relationships to reduce duplicated
approximation hardware.
A fused LOG--antilog converter shares CSD arithmetic using similar
approximation slopes~\cite{Xiong:ShiftAdd21}, while SM-LUT shares LUT
structure through symmetric mapping~\cite{Chen:SMLUT21}.
Inverse-function reuse may nevertheless require searching for the
corresponding LUT interval.
For an $N_s$-segment coefficient LUT, parallel search uses $O(N_s)$
comparators in $O(1)$ steps, whereas binary search uses $O(1)$ comparators
over $O(\log N_s)$ sequential steps~\cite{Zhang:Base2Softmax22}.
Table~\ref{tab:inverse_search} summarizes this trade-off.

EMLUT instead uses search-free reverse addressing to derive the LOG-side
address directly, with a small correction LUT compensating for the
resulting approximation residual.

\section{EMLUT Design Methodology}
\label{sec:methodology}
\vspace{-0.3em}

\begin{figure*}[t]
\vskip -2pt
\centering
\includegraphics[width=\textwidth]{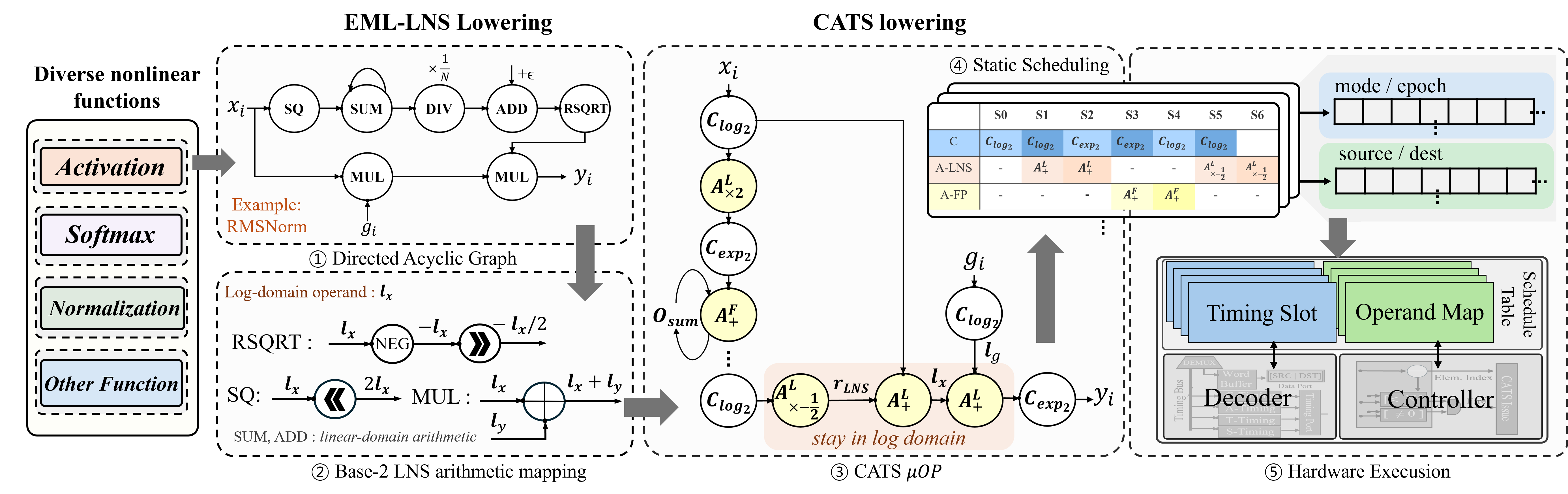}
\vskip -4pt
\caption{EMLUT design flow from EML/LNS-based function lowering and CATS
$\mu$OP generation to static scheduling, encoding, and schedule-driven
hardware execution; RMSNorm is shown as an example.}
\label{fig:methodology_overview}
\vskip -10pt
\end{figure*}

EMLUT transforms the computation graph of a nonlinear function into a
$\mu$OP graph executable on hardware resources shared across functions.
Given operation latencies and resource constraints, the compiler determines
the issue timing and data mapping of each $\mu$OP at compile time.
The resulting schedule is encoded for lightweight hardware replay, avoiding
runtime dependency checking and dynamic issue selection.
Fig.~\ref{fig:methodology_overview} summarizes the overall design flow.

\vspace*{-0.4em}
\subsection{EML-Based $\mu$OP Lowering}
\label{sec:lowering}
\vspace*{-0.2em}

EMLUT lowers diverse nonlinear functions into a common set of $\mu$OPs
supported by shared execution resources.
These resources are organized into four functional groups:
\textbf{C}onversion, \textbf{A}rithmetic, \textbf{T}est, and
\textbf{S}caling, collectively termed \emph{CATS}.
They perform domain conversion, arithmetic, comparison, and scaling,
respectively.
The Arithmetic group is further divided into A-LNS for log-domain
arithmetic and A-FP for linear-domain floating-point (FP) arithmetic.
Table~\ref{tab:cats_actions} summarizes the implemented CATS $\mu$OP set.

\begin{table}[t]
\centering
\caption{CATS $\mu$OP set implemented in EMLUT.}
\vskip -3pt
\label{tab:cats_actions}
\footnotesize
\setlength{\tabcolsep}{3pt}
\renewcommand{\arraystretch}{1.20}

\begin{tabularx}{\columnwidth}{
@{}
>{\raggedright\arraybackslash}p{0.21\columnwidth}
>{\raggedright\arraybackslash}p{0.30\columnwidth}
>{\raggedright\arraybackslash}X
@{}
}
\hline
\textbf{Unit} & \textbf{$\bm{\mu}$OP} & \textbf{Function} \\
\hline

C (Conversion) &
$\mathrm{C\_LOG2}$ \newline
$\mathrm{C\_EXP2}$ &
Linear $\rightarrow$ log \newline
Log $\rightarrow$ linear \\
\hline

\multirow{3}{*}{A (Arithmetic)} &
$\mathrm{A\_LADD}$, $\mathrm{A\_LSUB}$ &
Add/subtract log magnitudes \\

&
$\mathrm{A\_LSCALE}$ &
Scale log magnitudes \\

&
$\mathrm{A\_FADD}$, $\mathrm{A\_FSUB}$ &
Linear-domain FP add/subtract \\
\hline

T (Test) &
$\mathrm{T\_MIN}$, $\mathrm{T\_MAX}$ &
Minimum/maximum comparison \\
\hline

S (Scaling) &
$\mathrm{S\_LOG2E}$ \newline
$\mathrm{S\_ABS}$ &
Base-2 argument scaling \newline
Absolute-value transform \\
\hline
\end{tabularx}
\vskip 2pt
\end{table}

The compiler first simplifies the EML-based representation by eliminating
redundant operations and merging duplicate subexpressions.
The remaining computations form a directed acyclic graph (DAG), whose
edges capture producer--consumer dependencies; each shared subexpression
is evaluated once and reused by multiple consumers.
The simplified graph is then mapped to CATS $\mu$OPs using base-2 LNS
arithmetic.
Multiplication and division become addition and subtraction of logarithmic
magnitudes, while reciprocal and reciprocal square root become scaling by
$-1$ and $-1/2$, respectively.
Ordinary addition and subtraction remain in the linear domain.

As an example, consider SiLU, an activation function widely used in
Transformer-based models~\cite{Shazeer:SwiGLU20,Touvron:LLaMA23}:
\begin{equation}
\begin{aligned}
\ell_\sigma:\quad &
\mathrm{A\_FSUB}
\rightarrow
\mathrm{S\_LOG2E}
\rightarrow
\mathrm{C\_EXP2}
\\[-1mm]
&
\rightarrow
\mathrm{A\_FADD}
\rightarrow
\mathrm{C\_LOG2}
\rightarrow
\mathrm{A\_LSCALE}
\\[0.5mm]
\ell_x:\quad &
\mathrm{C\_LOG2}(|x|)
\\[0.5mm]
\ell_y:\quad &
(\ell_x,\ell_\sigma)
\xrightarrow{\mathrm{A\_LADD}}
\ell_y
\xrightarrow{\mathrm{C\_EXP2}}
|\operatorname{SiLU}(x)|.
\end{aligned}
\label{eq:silu_cats}
\end{equation}

The first three $\mu$OPs generate $e^{-x}$, while the subsequent
$\mathrm{A\_FADD}$, $\mathrm{C\_LOG2}$, and $\mathrm{A\_LSCALE}$
operations produce $\ell_\sigma=-\log_2(1+e^{-x})$.
Rather than converting the sigmoid result back to the linear domain, EMLUT
retains it in the log domain and directly combines it with $\ell_x$.
This replaces the final multiplication with log-domain addition and avoids
an unnecessary intermediate domain conversion.
The resulting CATS $\mu$OP graph and its dependencies are then passed to
the hardware-aware static scheduler.

\vspace{-0.3em}
\subsection{Shared LOG--EXP Approximation}
\label{sec:logexp_approx}
\vspace{-0.2em}

LOG and EXP conversions recur throughout EML/LNS-based nonlinear-function
evaluation.
EMLUT combines base-2 range decomposition with their functional relationship
to share a LOG-basis coefficient LUT and interpolation datapath.

For a nonzero LOG input $x$, its sign is handled separately and its
magnitude is decomposed as $|x|=2^k(1+u)$, while an EXP input $y$ is
decomposed as $y=n+v$, where $k,n\in\mathbb{Z}$ and $0\leq u,v<1$.
The nonlinear fractional components are
$H(u)=\log_2(1+u)$ and $G(v)=2^v-1$, yielding
$\log_2|x|=k+H(u)$ and $2^y=2^n(1+G(v))$.
The basis functions satisfy the exact inverse relation $G(v)=H^{-1}(v)$.
Because the integer components require only addition or power-of-two
scaling, nonlinear approximation is confined to the normalized fractional
domain.
The shared $H$ approximation additionally supports the right endpoint at
$1$ for mirrored EXP evaluation.

For LOG evaluation, EMLUT stores one coefficient record for each of the
$N_s$ uniform segments of $H$ and applies CSD-based PWL interpolation, replacing slope multiplication with shifts and additions.
For EXP evaluation, EMLUT stores no separate $G$ coefficients and performs
no inverse-interval search.
Instead, the same LOG-side PWL approximation is reused through
$G(v)\approx1-H(1-v)$.
With exact $H$, this mirror approximation has a maximum absolute residual
of approximately $4.20\times10^{-3}$ over $v\in[0,1]$, allowing the
remaining error to be corrected using a small LUT.

For uniform segmentation, let $v=(j+\delta)/N_s$, where
$j\in\{0,\ldots,N_s-1\}$ and $0\leq\delta<1$.
Then
$1-v=((N_s-1-j)+(1-\delta))/N_s$,
so reverse addressing directly selects segment $N_s-1-j$ and mirrored
local coordinate $1-\delta\in(0,1]$.
This mapping eliminates inverse-interval comparisons while preserving the
required right endpoint.

With PWL output $\widehat{H}$, the EXP approximation becomes
\begin{equation}
\widehat{G}(v)=1-\widehat{H}(1-v)+C(i_v),
\label{eq:reverse_exp}
\end{equation}
where $C(i_v)$ compensates for the remaining EXP approximation error.
For an $N_c$-entry correction LUT,
$i_v=\lfloor N_c v\rfloor\in\{0,\ldots,N_c-1\}$; the index is derived
directly from the original EXP fraction $v$ and is independent of the
mirrored $H$-LUT address.
The final approximations are
\begin{equation}
\log_2|x|\approx k+\widehat{H}(u),
\qquad
2^y\approx2^n\left(1+\widehat{G}(v)\right).
\label{eq:logexp_reconstruction_approx}
\end{equation}

Thus, LOG and EXP share one LOG-basis coefficient LUT and CSD-PWL datapath,
while the EXP path adds only reverse-address generation and a small
residual-correction LUT.
This eliminates separate EXP coefficient storage and comparator-based
inverse-address searches.

\vspace{-0.3em}
\subsection{Hardware-Aware Static Scheduling and Encoding}
\label{sec:static_scheduling}
\vspace{-0.2em}

EMLUT schedules the lowered CATS $\mu$OP graph at compile time under data
dependencies, path-dependent result availability, and shared-resource
constraints.
For repeated vector computations, EMLUT uses a \emph{Period--Slot} schedule,
where each period contains $P$ logical schedule steps and each slot denotes
an issue position.
$\mu$OP $v$ for element $i$ is issued at
\begin{equation}
t(v,i)=t_0+(i+e_v)P+s_v,
\label{eq:period_slot}
\end{equation}
where $t_0$ starts the vector region, $s_v\in\{0,\ldots,P-1\}$ is the slot,
and $e_v$ is the epoch, specifying the number of periods after $t_0+iP$ at
which the operation is issued.
Thus, $P$ is the initiation interval between successive vector elements in
logical steps.
Under this schedule, a dependence from $\mu$OP $a(i)$ to $\mu$OP $b(i+d)$
requires $(d+e_b-e_a)P+s_b-s_a\geq\lambda_{a,b}$, where $\lambda_{a,b}$
is the minimum issue separation determined by producer completion and the
selected data-transfer path, with $d=0$ for intra-element dependencies and
$d>0$ for inter-element recurrences such as reduction updates.

\begin{figure*}[t]
\vskip -2pt
\centering
\includegraphics[width=\textwidth]{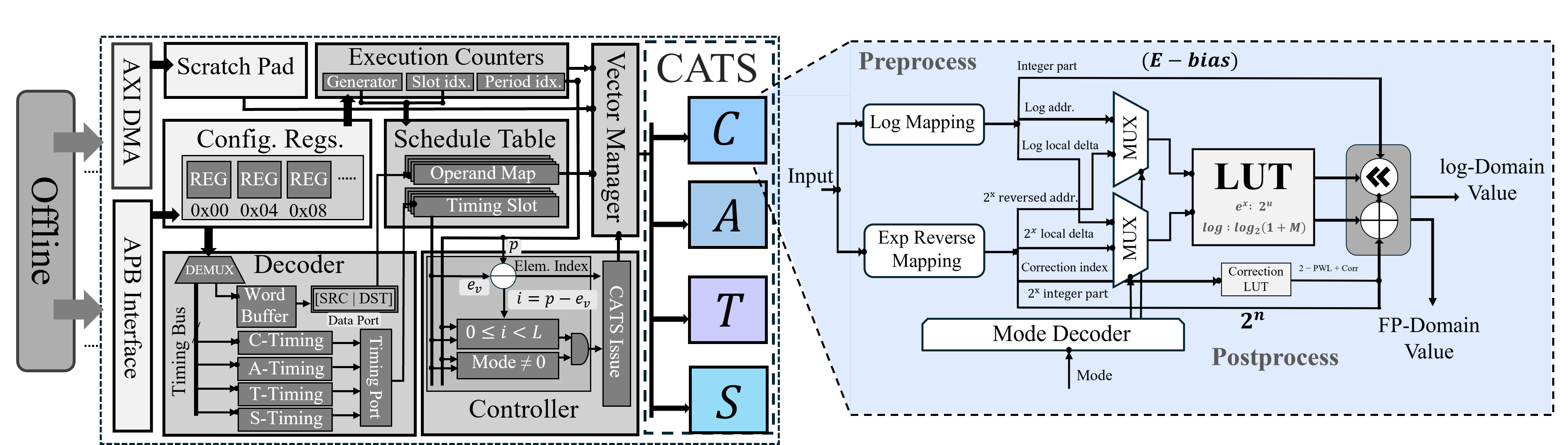}
\caption{EMLUT architecture. The schedule-driven CATS engine replays Timing Slot and Operand Map entries (left), while the shared LOG--EXP datapath reuses a CSD-PWL core through reverse addressing and residual correction (right).}
\label{fig:architecture}
\vskip -8pt
\end{figure*}

Resource issue capacity is modeled separately from result availability:
each resource accepts at most one $\mu$OP per logical step, while
$\mu$OPs on different resources may occupy the same slot at different epochs.
Thus, successive vector elements can overlap; for example, an epoch-0
operation for the current element can execute concurrently with an epoch-1
operation for the preceding element on another resource.

Rather than storing per-element instruction sequences, the compiler stores
each operation's slot and epoch once and replays the pattern across the
vector.
Candidate schedules are searched over a bounded space in increasing order
of $P$.
Among feasible schedules with the same $P$, the compiler minimizes producer
stages requiring explicit storage, including cross-phase values and final
outputs.
Physical allocation then assigns operand sources and result destinations
from value lifetimes while checking live-range and write-conflict
constraints.

Each schedule region (\emph{generator}) encodes $\mu$OP type and epoch in
the \emph{Timing Slot}, and operand/result mappings in the \emph{Operand Map}.
An iterative generator replays its Period--Slot pattern across vector
elements, whereas a scalar generator executes its slots once.
Reduction kernels use an ordered sequence of generators within one loaded
program.

\vspace{-0.1em}
\section{EMLUT Hardware Architecture}
\label{sec:architecture}
\vspace{-0.2em}

Fig.~\ref{fig:architecture} shows the EMLUT architecture, comprising a schedule-driven CATS engine and a shared LOG--EXP
Conversion datapath.
Compile-time-generated schedules and data mappings determine operation issue,
operand routing, and result placement, while input activations reside in the
scratchpad.

\vspace{-0.4em}
\subsection{Schedule-Driven CATS Execution}
\label{sec:cats_execution}
\vspace{-0.2em}

EMLUT uses a vector row as its basic execution unit, matching nonlinear
kernels dominated by elementwise operations and vector-wise reductions such
as LayerNorm and Softmax~\cite{Wang:LightSeq2_22}.
During configuration, the compiled execution information from
Section~\ref{sec:static_scheduling} is transferred through APB and decoded
into Timing Slot and Operand Map entries in the Schedule Table.
Timing Slot entries specify issued CATS $\mu$OPs, while Operand Map entries
specify operand sources and result destinations; configuration registers
store the vector length and replay parameters.

At runtime, execution counters track the current generator, slot index, and
period index.
For a vector row of length $L$, period $p$ and epoch $e_v$ identify element
$i=p-e_v$ according to Eq.~\eqref{eq:period_slot}; the condition
$0\leq i<L$ gates issue during pipeline fill and drain.
The current generator and slot select the corresponding Schedule Table
entries, and the Controller generates issue signals for the CATS units
specified by the Timing Slot.
In parallel, the Vector Manager uses the Operand Map to select operands from
the scratchpad or forwarding paths and route them to the corresponding
execution units.
Results are written to their assigned destinations or forwarded to
subsequent $\mu$OPs.
When producer--consumer timing permits, direct forwarding avoids unnecessary
scratchpad write--read round trips.

For kernels containing both reduction and elementwise regions, the
compile-time schedule is encoded as multiple generators within the same
program.
The Controller advances to the next generator only after the current one
completes and its pending results are drained, ensuring that required
reduction results are available before the subsequent region begins.
When operand data are unavailable, a common execution-advance signal stalls
the execution counters and datapath state together while memory transfers
continue, preserving the relative timing of operation issue, result
availability, and writeback.
Runtime replay therefore requires only counter progression, table lookup,
and operand routing, while dependency analysis and scheduling remain
compile-time tasks.

\subsection{Shared LOG--EXP Conversion Datapath}
\label{sec:shared_logexp}

The Conversion resource jointly implements LOG and EXP using the range
decomposition in Section~\ref{sec:logexp_approx}, separating each input
into a coarse component handled by exponent/scaling logic and a fractional
component requiring nonlinear approximation.
Because recurring LOG--EXP conversions make coefficient storage and
interpolation important hardware costs~\cite{Yu:NNLUT22,Wu:LowComplexity25},
EMLUT shares a LOG-basis coefficient LUT and CSD-based PWL datapath between
the two modes, retaining only lightweight mode-dependent mapping and
EXP-specific residual correction.

In LOG mode, the normalized fractional input directly determines the LUT
segment and local interpolation coordinate.
In EXP mode, address generation maps the fractional input to the mirrored
LOG-side coordinate derived in Section~\ref{sec:logexp_approx}.
For uniform segmentation, this reduces to reversing the segment index and
reflecting the within-segment coordinate, allowing direct reuse of the
LOG-side LUT and PWL datapath without comparator-based inverse-address
search.

The shared PWL datapath uses CSD-encoded segment slopes, replacing slope
multiplication with shift-and-add/subtract operations and eliminating a
dedicated interpolation multiplier.
For EXP, a small correction LUT operates in parallel with PWL evaluation,
and its output is combined with the mirrored PWL result according to
Eq.~\eqref{eq:reverse_exp}.

Finally, the coarse and fractional components reconstruct the LOG or EXP
output according to Eq.~\eqref{eq:logexp_reconstruction_approx}.
The shared core therefore avoids separate EXP coefficient storage,
interpolation hardware, and inverse-address search logic, requiring only
reverse addressing and residual correction.

\vspace{-0.1em}
\section{Evaluation}
\label{sec:evaluation}
\vspace{-0.1em}

\vspace{-0.1em}
\subsection{Prototype and Experimental Setup}
\label{sec:eval_setup}
\vspace{-0.1em}

\begin{figure}[t]
\vskip -2pt
\centering
\includegraphics[width=\columnwidth]{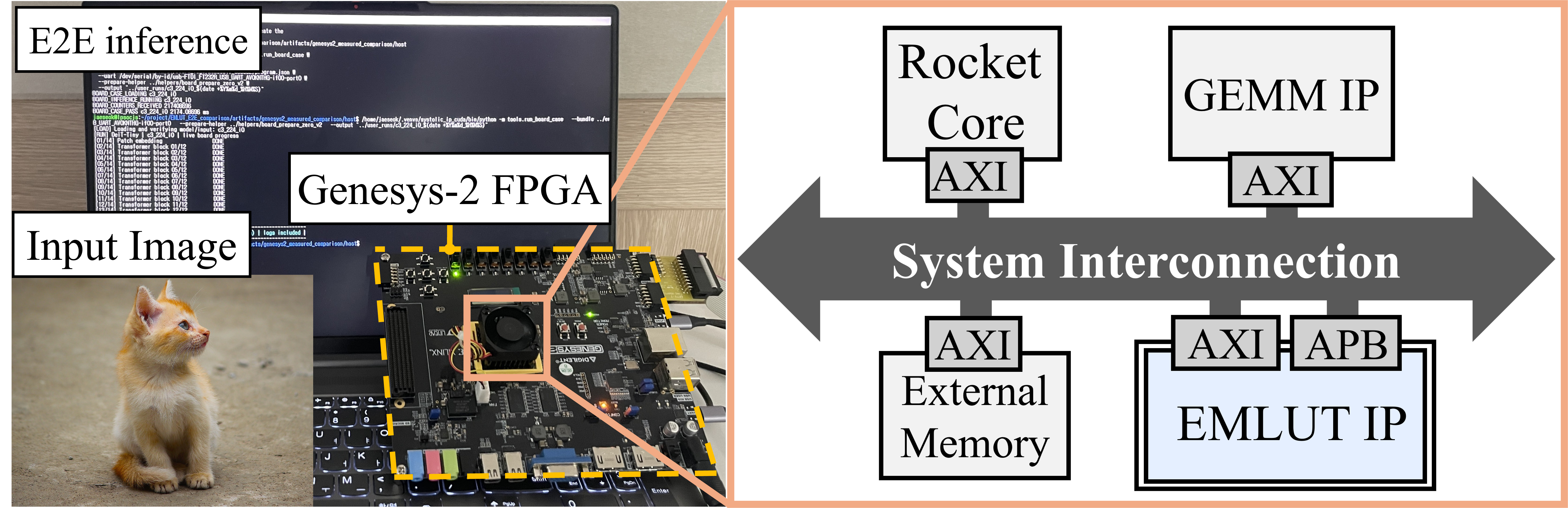}
\vskip -4pt
\caption{System-level prototype of the EMLUT-integrated RISC-V processor
on the Genesys~2 FPGA board.}
\label{fig:fpga_prototype}
\vskip -2pt
\end{figure}

EMLUT is implemented in Verilog RTL and integrated into a processor platform based on the Rocket RISC-V core~\cite{Rocket}, as shown in \refFigure{fig:fpga_prototype}.
SoC integration is performed using RISC-V eXpress (RVX), an EDA tool employed in prior RISC-V SoC designs~\cite{Han:IoT2021,Park:TCASI24,Lee:IoTJ25,Jeon:DAC25,kwak:DATE26,Min:DAC26}.
The complete SoC, including the Rocket core, EMLUT, system memory, a lightweight NoC~\cite{Han:TCAD18}, and peripherals, is prototyped on a Digilent Genesys~2 FPGA board~\cite{Digilent} at 100~MHz.
The prototype is used for functional validation, kernel-level evaluation, and E2E inference timing.
Kernel-level evaluation compares EMLUT against an FP32 software baseline running on the Rocket core and using its FPU.
\refTable{tab:fpga_resources} summarizes FPGA resource usage.

\begin{table}[t]
\centering
\caption{FPGA resource usage of the EMLUT processor.}
\vskip -4pt
\label{tab:fpga_resources}
\footnotesize
\renewcommand{\arraystretch}{1.05}

\resizebox{0.88\columnwidth}{!}{%
\begin{tabular}{lrrrr}
\hline
{Processor IP} & {LUTs} & {FFs} & {DSPs} & {BRAMs} \\
\hline
Rocket core & 15,028 & 9,890 & 4 & 12 \\
SoC logic / memory & 17,646 & 23,917 & 0 & 16 \\
\rowcolor{gray!15}
\textbf{EMLUT} &
\textbf{12,848} &
\textbf{5,756} &
\textbf{0} &
\textbf{3} \\
\hline
\end{tabular}%
}
\vskip 2pt
\end{table}

For numerical evaluation, EMLUT uses $N_s=16$ shared $H$-basis PWL
segments and a 32-entry residual-correction LUT for EXP.
Individual operations are compared with FP32 references, while layer-level
evaluation uses complete Softmax rows and normalization vectors collected
from FP32 Qwen2.5-3B and GPT-2 inference on
WikiText-2~\cite{Merity:WikiText17}.
The numerical model reproduces the implemented approximation and
finite-precision behavior, including LUT coefficients, residual correction,
and intermediate rounding.
Perplexity (PPL) is evaluated on the full WikiText-2 test split with each model's native
tokenizer, a 1024-token context, and 512-token stride.

For ASIC evaluation, EMLUT is synthesized using Synopsys Design
Compiler in a 14\,nm technology at 100\,MHz.
Post-synthesis, pre-layout power is estimated in PrimeTime PX using gate-level VCD activity.
Full-request energy is evaluated from the first APB configuration
transaction through final output DMA completion, including input DMA,
program/configuration loading, execution, and output DMA.
The energy accounting includes accelerator logic, RF, control,
APB/AXI/DMA logic, and on-chip SRAM macros, while host-processor,
external-DDR, and board power are excluded.

For E2E evaluation, batch-1 W8A8 DeiT-Tiny is evaluated at
$224\times224$ and $384\times384$ with identical INT8 GEMM, DDR3, and
sigmoid-based GELU$^\ast$ configurations.
Only nonlinear execution differs: Rocket software or one EMLUT core.
E2E timing includes internal transfers, quantization conversions, and
runtime control with inputs and weights preloaded, excluding host transfers
and preprocessing.

\vspace{-0.4em}
\subsection{Numerical Accuracy and Model Quality}
\label{sec:accuracy}
\vspace{-0.2em}

\begin{figure}[t]
\vskip -2pt
    \centering
    \includegraphics[width=\columnwidth]{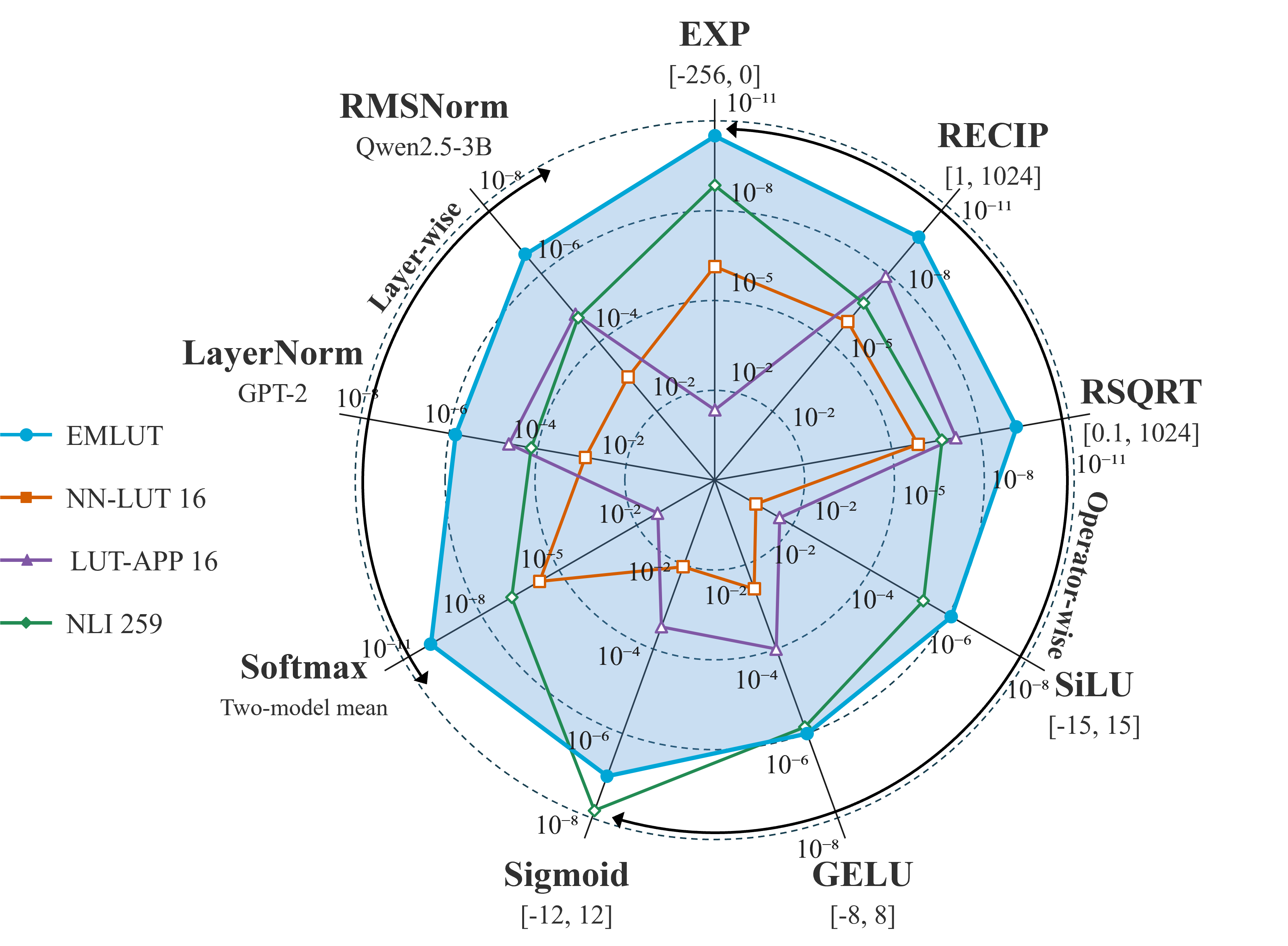}
    \vskip -4pt
\caption{MSE comparison of operations and nonlinear layers.
Operation results use 65,537 uniformly sampled FP32 inputs;
layer-level results use inputs collected from FP32 Qwen2.5-3B
and GPT-2 inference on WikiText-2.}
    \label{fig:accuracy}
    \vskip -6pt
\end{figure}

\begin{table}[t]
 \vspace{-4pt}
\centering
\caption{WikiText-2 perplexity.}
\label{tab:ppl}
 \vskip -4pt
\renewcommand{\arraystretch}{1.1}

\resizebox{0.98\columnwidth}{!}{%
\footnotesize
\begin{tabular}{lccc}
\toprule
\multirow{2.5}{*}{\textbf{Model}} &
\multirow{2.5}{*}{\makecell{\textbf{FP32}\\\textbf{Baseline}}} &
\multicolumn{2}{c}{\textbf{EMLUT}} \\
\cmidrule(lr){3-4}
& &
\textbf{FP32 ($\Delta$PPL)} &
\textbf{FP16 ($\Delta$PPL)} \\
\midrule

Qwen2.5-3B &
7.6055 &
7.6569 (\textbf{+0.676\%}) &
7.6571 (\textbf{+0.678\%}) \\

GPT-2 &
24.3562 &
24.3320 (\textbf{$-$0.099\%}) &
24.3349 (\textbf{$-$0.087\%}) \\

\bottomrule
\end{tabular}%
}

\par\vspace{3pt}
\begin{minipage}{0.95\columnwidth}
\scriptsize
\raggedleft
EMLUT FP32/FP16 denote the I/O precision of nonlinear operations. \\
$\Delta$PPL is relative to the FP32 baseline; lower is better.
\end{minipage}

\end{table}

Fig.~\ref{fig:accuracy} compares the mean squared error (MSE) of EMLUT
with existing LUT-based approximation methods at the individual-operation
and nonlinear-layer levels.
EMLUT achieves the lowest MSE for five of six individual operations and
for all evaluated Softmax, LayerNorm, and RMSNorm cases.
For EXP, reciprocal (RECIP), and reciprocal square root (RSQRT), EMLUT
achieves $44.9$--$112.0\times$ lower MSE than the lowest-error competing
baseline; Sigmoid is the only exception, for which NLI achieves the lowest
MSE.

The low numerical error is preserved when multiple operations are composed
into complete nonlinear layers.
Compared with the best-performing baseline for each layer, EMLUT achieves
$16.2\times$ and $55.5\times$ lower MSE than
LUT-APP~\cite{Yoon:LUTAPP26} for LayerNorm and RMSNorm, respectively, and
$1094.8\times$ and $1513.6\times$ lower MSE than
NLI~\cite{Yu:NLI26} for Softmax on Qwen2.5-3B and GPT-2, respectively.

LUT-based approximation accuracy depends on LUT configuration and range;
coefficients optimized over restricted intervals may incur larger errors on
workload tails or outliers~\cite{Yu:NNLUT22,Yoon:LUTAPP26}.
In contrast, the range decomposition in Section~\ref{sec:logexp_approx}
confines LOG--EXP approximation to a bounded fractional domain.
This bounds the approximation domain, but not reconstructed output error
independently of the input.
Under the evaluated distributions, EMLUT maintains low MSE for nonlinear
layers composed of multiple $\mu$OPs.

\begin{table*}[t]
\centering
\vspace{-7pt}

\caption{Implementation summary of representative nonlinear hardware.}
\label{tab:programmable_nonlinear}

\vspace{-4pt}

\renewcommand{\arraystretch}{1.02}
\setlength{\tabcolsep}{3pt}

\resizebox{0.96\textwidth}{!}{%
\begin{tabular}{@{\hspace{1em}}lccccccc@{\hspace{1em}}}
\toprule
\textbf{Work} &
\textbf{Tech./Freq.} &
\textbf{Prec.} &
\textbf{HW Type} &
\makecell{\textbf{Area}\\\textbf{(mm$^2$)}} &
\makecell{\textbf{Power}\\\textbf{(mW)}} &
\textbf{Evaluation Scope} &
\textbf{Reported/Derived Metrics} \\
\midrule

NN-LUT$^\dagger$~\cite{Yu:NNLUT22} &
28\,nm / 1\,GHz &
FP16 &
Scalar engine &
0.02324 &
46.0 &
Function unit &
\makecell{1.00 Goutput/s} \\

RI-LUT$^\dagger$~\cite{Kim:RangeInvariant23} &
28\,nm / 1\,GHz &
FP16 &
Scalar engine &
0.02365 &
48.0 &
Function unit &
\makecell{1.00 Goutput/s} \\

NLI~\cite{Yu:NLI26} &
28\,nm / 1\,GHz &
FP16 &
\makecell{Scalar engine} &
0.007787 &
34.0 &
Function unit &
\makecell{1.00 Goutput/s} \\

\midrule

PICACHU~\cite{Qin:PICACHU25} &
45\,nm / 1\,GHz &
FP32/16, INT32/16 &
Programmable CGRA &
1.000 &
64.2 &
4$\times$4 CGRA only$^{a}$ &
\makecell{2.95$\times$ perf.;\\3.35$\times$ energy eff.} \\

LoRA~\cite{dai2026lora} &
40\,nm / $\sim$475\,MHz &
\makecell{FP32, Q16.16} &
Programmable CGRA SoC &
3.504$^{b}$ &
NR &
Full SoC$^{b}$ &
\makecell{2.18$\times$ perf.;\\2.13$\times$ energy eff.} \\

\textbf{EMLUT} &
14\,nm / 100\,MHz &
FP16 &
\textbf{Programmable accelerator} &
\textbf{0.01922} &
\textbf{0.570--0.696} &
\textbf{Full IP incl. SRAM} &
\makecell{\textbf{27.1--94.6$\times$}\\
\textbf{vs. Rocket SW}} \\

\bottomrule
\end{tabular}%
}

\vspace{2pt}

\begin{minipage}{0.96\textwidth}
\scriptsize
NR: not reported.
$^\dagger$NN-LUT and RI-LUT values follow NLI's common 28\,nm,
1\,GHz implementations.
$^{a}$PICACHU excludes the systolic array and 40-KiB shared buffer.
$^{b}$LoRA area is the released full-SoC cell area.
Area and power values use each work's reported scope without
technology or scope normalization.
\end{minipage}

\vspace{-6pt}
\end{table*}

\begin{figure}[t]
\vskip -2pt
    \centering
    \vskip -6pt
    \includegraphics[width=\columnwidth]
        {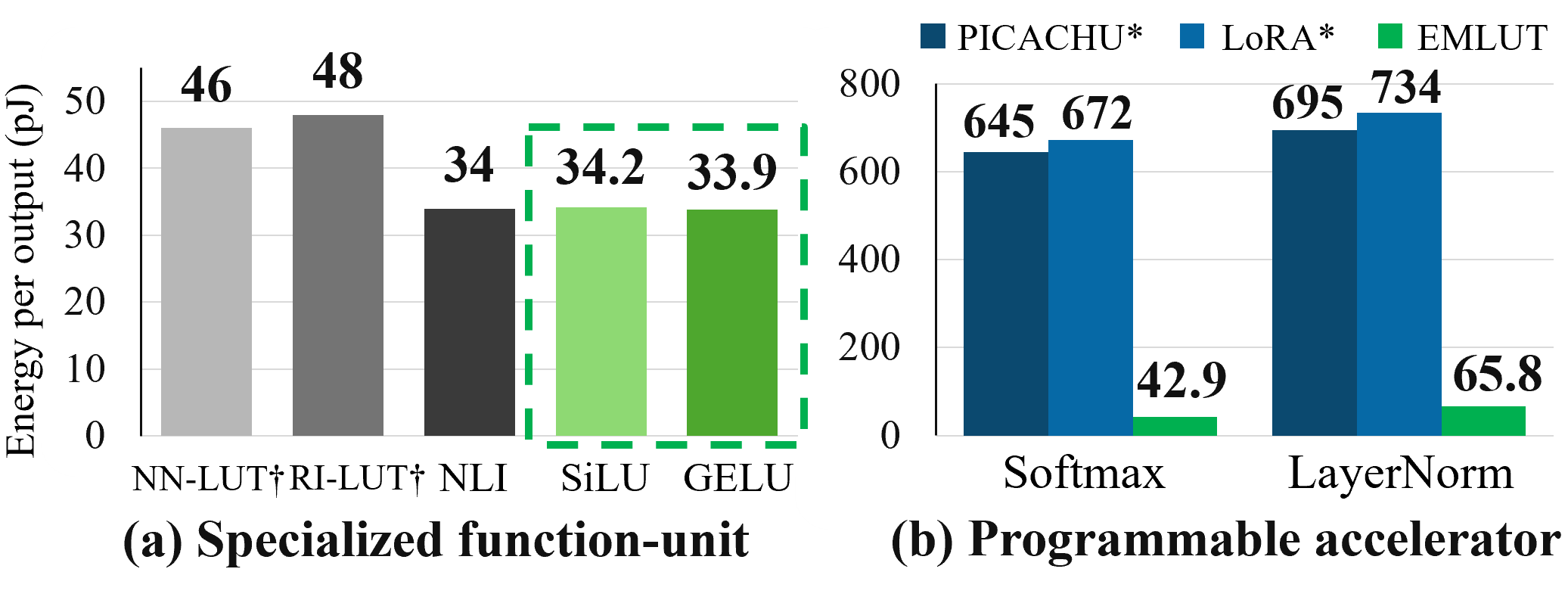}
    \vskip -6pt
\caption{Energy/output for
(a) specialized elementwise nonlinear-function units and
(b) programmable nonlinear accelerators.}
    \label{fig:evaluation}
    \vskip -2pt
\end{figure}

For model-level evaluation, all occurrences of Softmax,
normalization, and activation functions supported by EMLUT are replaced
by the corresponding EMLUT implementations in Qwen2.5-3B and GPT-2,
while the remaining model operations and weights are kept at the baseline
precision.
As shown in Table~\ref{tab:ppl}, both FP32 and FP16 EMLUT
configurations preserve model-level quality on WikiText-2,
with a maximum perplexity increase of only $0.678\%$.
The slight PPL decreases observed for GPT-2 are not interpreted
as systematic accuracy improvements, but indicate negligible
model-level degradation.

\vspace{-0.5em}
\subsection{Energy Efficiency}
\label{sec:energy_area}
\vspace{-0.2em}

Because EMLUT targets resource-constrained edge systems, energy per output
is used as the primary hardware-efficiency metric.
We compare EMLUT against specialized elementwise function units and programmable accelerators supporting complete nonlinear kernels.
Table~\ref{tab:programmable_nonlinear} summarizes the implementation
characteristics, evaluation scopes, and reported metrics of the compared
designs.

Fig.~\ref{fig:evaluation}(a) provides cross-technology context by comparing EMLUT's full-request SiLU and GELU energy with function-unit results for NN-LUT~\cite{Yu:NNLUT22}, RI-LUT~\cite{Kim:RangeInvariant23}, and NLI~\cite{Yu:NLI26}.
The peer values use NLI's common 28\,nm, 1\,\,GHz implementations, whereas EMLUT uses 14\,nm and 100\,MHz; no technology or scope normalization is applied, and the differences summarized in Table~\ref{tab:programmable_nonlinear} therefore remain.
At these operating points, EMLUT reduces energy per output by $25.7$--$29.4\%$ relative to NN-LUT and RI-LUT while remaining comparable to NLI, despite including programmable storage, schedule replay, control, and data movement for the complete request.

For complete nonlinear kernels, we re-evaluate the public RTL of PICACHU~\cite{Qin:PICACHU25} and LoRA~\cite{dai2026lora}, denoted PICACHU* and LoRA*, under the same 14\,nm, 100\,MHz post-synthesis flow as EMLUT.
All three designs use the same model-derived inputs and kernel dimensions over complete requests including setup, data transfers, and execution.
This aligns process, frequency, workload, and request boundaries while preserving each design's native microarchitecture and precision.
PICACHU* and LoRA* exclude data-SRAM macro bodies, whereas EMLUT includes its on-chip SRAM macros; host-processor, external-DDR, and board power are excluded for all three designs.
Energy per output is average request power times request latency divided by output count.
As shown in Fig.~\ref{fig:evaluation}(b), EMLUT achieves $90.5$--$93.3\%$ lower energy per output than the lower-energy peer for each evaluated kernel.

In the PICACHU* and LoRA* runs, $71.7$--$86.1\%$ of request energy accrues outside reconfigurable-fabric execution intervals, showing that request-level overheads materially affect full-request energy.
Thus, the savings in Fig.~\ref{fig:evaluation}(b) characterize setup-inclusive full-request efficiency rather than isolated fabric-execution efficiency.
For these workloads, EMLUT achieves low full-request energy while supporting programmable elementwise and reduction-based execution through compiled schedule replay over shared CATS and LOG--EXP resources, without a general reconfigurable fabric.

\subsection{Kernel-Level and End-to-End Acceleration}
\label{sec:kernel_acceleration}

To evaluate acceleration in an integrated processor environment, EMLUT is
compared with C software execution on the RISC-V core in the same processor
prototype.
Table~\ref{tab:kernel_speedup} reports the execution latency of the six
evaluated nonlinear kernels.
EMLUT achieves $27.1$--$94.6\times$ speedup over software execution,
with a geometric mean speedup of $56.7\times$.
The largest speedup is obtained for Sigmoid at $94.6\times$, while
LayerNorm and RMSNorm achieve $27.1\times$ and $27.6\times$,
respectively.

\begin{table}[t]
    \centering
    \caption{Kernel execution latency and speedup.}
    \vskip -4pt
    \label{tab:kernel_speedup}
    \scriptsize
    \setlength{\tabcolsep}{3.0pt}
    \renewcommand{\arraystretch}{1.1}

    \begin{tabular}{lrrrrrr}
         \toprule
        & \textbf{Softmax}
        & \textbf{LayerNorm}
        & \textbf{RMSNorm}
        & \textbf{SiLU}
        & \textbf{Sigmoid}
        & \textbf{GELU$^{*}$} \\
        \midrule

        RISC-V SW (ms)
        & 8.130 & 3.470 & 2.570
        & 6.970 & 6.920 & 7.210 \\

        EMLUT (ms)
        & 0.102 & 0.128 & 0.093
        & 0.089 & 0.073 & 0.096 \\

        \textbf{Speedup ($\times$)}
        & \textbf{79.7} & \textbf{27.1}
        & \textbf{27.6} & \textbf{78.0}
        & \textbf{94.6} & \textbf{75.3} \\
         \bottomrule
    \end{tabular}

    \vspace{2pt}
    \begin{minipage}{0.98\columnwidth}
\scriptsize
\raggedleft
$^{*}$Rocket SW and EMLUT use the same sigmoid-based GELU formulation.
\end{minipage}
\end{table}

Both implementations process identical kernel inputs with $L=1024$.
The Rocket baseline is compiled with \texttt{-O3} and uses FP32/libm
computation with packed-FP16 I/O, while EMLUT latency includes
program/configuration loading and kernel execution.
For E2E evaluation, Table~\ref{tab:e2e_speedup} reports $6.80\times$ and
$8.54\times$ speedups for $224\times224$ and $384\times384$ inputs,
respectively, including internal transfers, quantization conversions, and
runtime overheads.

\begin{table}[t]
\centering
\caption{E2E DeiT-Tiny inference latency and speedup.}
\label{tab:e2e_speedup}
\vskip -4pt
\scriptsize
\setlength{\tabcolsep}{4pt}
\renewcommand{\arraystretch}{1.05}

\begin{tabular}{cccc}
    \toprule
    \textbf{~Input (tokens)~}
    & \textbf{~Baseline (s)~}
    & \textbf{~EMLUT (s)~}
    & \textbf{~Speedup~} \\
    \midrule

    $224^2$ (197)
    & 14.786
    & 2.174
    & \textbf{6.80$\times$} \\

    $384^2$ (577)
    & 72.603
    & 8.505
    & \textbf{8.54$\times$} \\

    \bottomrule
\end{tabular}
\end{table}

\section{Conclusion}\label{sec:conclusion}
This paper presented EMLUT, a programmable nonlinear accelerator for
resource-constrained edge systems that combines EML-based lowering, base-2
LNS arithmetic, shared LOG--EXP approximation, and hardware-aware static
scheduling.
Compiled schedule replay enables the same shared execution resources to
support both elementwise functions and reduction-based nonlinear kernels.
In an FPGA prototype of an EMLUT-integrated RISC-V processor, EMLUT
achieves 27.1--94.6$\times$ kernel speedup and 6.80--8.54$\times$
end-to-end speedup for W8A8 DeiT-Tiny inference.
Under a common 14\,nm, 100\,MHz flow, EMLUT reduces energy per output by
90.5--93.3\% relative to the lower-energy programmable peer for
each evaluated kernel.
Evaluation on Qwen2.5-3B and GPT-2 shows a maximum relative WikiText-2 perplexity increase of 0.678\% over FP32 baselines.
These results demonstrate efficient programmable nonlinear acceleration for
edge AI via shared hardware and static scheduling.

\newpage
\bibliographystyle{IEEEtran}
\bibliography{ref}

\end{document}